\documentclass[fleqn,usenatbib]{mnras}

\usepackage{newtxtext,newtxmath}

\usepackage[T1]{fontenc}

\DeclareRobustCommand{\VAN}[3]{#2}
\let\VANthebibliography\thebibliography
\def\thebibliography{\DeclareRobustCommand{\VAN}[3]{##3}\VANthebibliography}

\usepackage{graphicx}	
\usepackage{amsmath}	
\usepackage{makecell} 
\usepackage{float}
\usepackage{booktabs} 
\usepackage{multirow}
\usepackage{url}
\usepackage{xcolor}

\title[Earth’s Detectability]{Earth's Detectability with the Gravitational Microlensing Technique Based on the \textit{G\MakeLowercase{aia}} DR3 Catalogue}

\author[T. Chulikorn et al.]{
T. Chulikorn,$^{1,2}$\thanks{E-mail: thansuda@narit.or.th}
S. Awiphan,$^{1,2}$\thanks{E-mail: supachai@narit.or.th}
N. A-thano,$^{1}$
O. Tasuya,$^{1}$
S. Suphapolthaworn,$^{3}$
and E. Kerins $^{4}$
\\
$^{1}$National Astronomical Research Institute of Thailand (Public Organization), 260 Moo 4, Donkaew, Mae Rim, Chiang Mai 50180, Thailand\\
$^{2}$M.S. program in Astronomy, Department of Physics and Materials, Faculty of Science,
Chiang Mai University, Chiang Mai, 50200, Thailand\\
$^{3}$Department of Cosmosciences, Graduate School of Science, Hokkaido University, Sapporo, Hokkaido 060-0810, Japan\\
$^{4}$Jodrell Bank Centre for Astrophysics, Department of Physics and Astronomy, The University of Manchester, Oxford Road, Manchester M13 9PL, UK\\
}

\date{Accepted XXX. Received YYY; in original form ZZZ}

\pubyear{\the\year{}}

\begin{document}
\label{firstpage}
\pagerange{\pageref{firstpage}--\pageref{lastpage}}
\maketitle

\begin{abstract}
Gravitational microlensing expanded the limit of exoplanet discovery to planets orbiting distant stars, including low-mass planets and Earth-like planets. From an alternative perspective, the same technique could allow extraterrestrial civilizations to detect Earth through the gravitational lensing effect produced by the Earth--Sun system. The regions of the sky where detections could occur were defined as the Earth Microlensing Zone (EMZ). In this work, we update the EMZ using the latest \textit{Gaia} DR3 catalogue from the previous work. The influence of magnitude limits is investigated by selecting \textit{Gaia} sources with limiting magnitudes ranging from $G \leq 15.0$ to $G \leq 20.0$ in intervals of 0.5 magnitudes. Our results show that including fainter stars significantly increases the Earth discovery rate, following an exponential dependence on the limiting magnitude. The total Earth discovery rate increases from 0.0692 events per year for the $G \leq 15.0$, to 11.3 events per year for the $G \leq 20.0$. The resulting EMZ regions are mostly concentrated toward the Galactic bulge, the LMC, and the SMC. These regions could be considered potential targets for future observational campaigns and SETI missions.

\end{abstract}

\begin{keywords} astrobiology -- gravitational lensing: micro -- planets and satellites: general -- stars: statistics
\end{keywords}



\section{Introduction}

The existence of life on other planets has been questioned for many years. As science and astronomy progressed, this question began to be investigated systematically. During the middle of the 20th century, the first attempt to search for signs of extraterrestrial life was enabled by radio astronomy \citep{Lovell_1955}. This led to the formation of the Search for Extraterrestrial Intelligence (SETI), a science-based project designed to discover evidence of extraterrestrial life \citep{Cocconi1959,Schwartz1961}. Evidence of extraterrestrial life was typically assumed by SETI methods to be found in radio or optical emissions. However, other techniques have been developed for detecting evidence of an intelligent observer as well \citep{tarter2001seti,Shostak2004}. In addition, SETI projects have often focused on targets identified by exoplanet search programs \citep{Harp_2016,Wright_2018,Traas_2021,Tao_2022}.

The rate of exoplanet discovery has grown rapidly. Currently, more than $6{,}300$ exoplanets with various masses and sizes have been confirmed \footnote{From NASA Exoplanet Archive: \url{https://exoplanetarchive.ipac.caltech.edu/}}. Contributions to these discoveries have been made by a variety of observational programmes and missions, including space-based surveys such as Kepler \citep{Borucki2005} and the Transiting Exoplanet Survey Satellite (TESS) \citep{Ricker_2014}, as well as ground-based projects. Among these, hundreds of planets have been discovered using gravitational microlensing, primarily via microlensing surveys such as the Optical Gravitational Lensing Experiment (OGLE) \citep{udalski1994}, the Microlensing Observations in Astrophysics (MOA) \citep{Bond_2001,Sumi_2003}, the Korea Microlensing Telescope Network (KMTNet) \citep{Kim2016}, and the United Kingdom Infrared Telescope (UKIRT) \citep{Shvartzvald2017}. The discovery of exoplanets is expected to be expanded through high-precision microlensing by upcoming missions, such as the NASA Nancy Grace Roman Space Telescope \citep{Nancy_2015} and the ESA Euclid mission \citep{Euclid_2011}.

While efforts by SETI are focused on the detection of signals transmitted by extra-terrestrial civilizations, an alternative perspective considers whether Earth itself could be detected by extra-terrestrial intelligent observers. The Earth's Transit Zone (ETZ), defined as the region of the sky from which the transit of Earth across the Sun can be detected by observers, provides a natural framework for the identification of potential extra-terrestrial observers capable of characterising Earth through transit observations \citep{Heller_2016,Sheikh_2020,Kaltenegger_2020,Kaltenegger_2021}. Building upon this concept, the possibility of Earth detection through gravitational microlensing was investigated by \citet{Suphapolthaworn}, who considered the planetary microlensing geometry of the Earth--Sun system. Using a sample of stars with $G \leq 20.0$ from the \textit{Gaia} DR2 catalogue \citep{Gaia2_2018}, a framework to estimate Earth's detectability was developed and the Earth Microlensing Zone (EMZ), which represents regions of the sky where microlensing signals produced by Earth could be detected by extra-terrestrial observers, was constructed.

As the \textit{Gaia} DR3 data\footnote{\textit{Gaia} DR3 online documentation: \url{https://gea.esac.esa.int/archive/documentation/GDR3}} \citep{Gaia3_2021,Gaia3_2023} have been released, the Earth Microlensing Zone (EMZ) is updated in this work, and improved target regions for future SETI missions are provided by this research. Using the latest \textit{Gaia} DR3 data, full-sky maps of three key parameters are constructed, including the microlensing probability, average caustic crossing time, and Earth discovery rate. How detectability varies with limiting magnitude is investigated by fitting parameters for each pixel over the entire sky and calculating predicted event rates as a function.

The map construction procedure is explained in Section~\ref{sec2:Map_construct}, in which the mathematical formulae, the method for dividing the entire sky, and the model applied to correct for interstellar extinction along the line of sight between Earth and an observer are covered. The resulting Earth detectability maps are illustrated, and the EMZ is discussed in Section~\ref{sec3:EarthDetect_map}. Following this, the magnitude-dependent models for star counts and total event rates are fitted and analysed in Section~\ref{sec4:model}. In Section~\ref{sec5:exoplanet}, the specific exoplanets of interest discovered within the EMZ are discussed. Finally, the main details and results of this work are summarised in Section~\ref{sec6:conclusion}.

\section{Earth Microlensing Map Construction}
\label{sec2:Map_construct}
The calculation procedures and methodology adopted in this study are based on the framework developed by \citet{Suphapolthaworn}, in which planetary microlensing equations are applied to derive these quantities and Earth Microlensing Zone (EMZ) maps are constructed using \textit{Gaia} DR2 data. The Earth--Sun system is assumed to act as a binary gravitational lens, producing microlensing phenomena for extraterrestrial observers located along the line of sight to a background source.

\subsection{Microlensing properties}
Three key microlensing properties are focused on in this work: the microlensing probability ($P$), the average caustic crossing time ($\langle t_E \rangle$), and the Earth discovery rate ($\Gamma$). 
The lensing geometry is characterised by the Einstein radius, while the microlensing cross section is determined by the binary-lens caustic structure. Following Equation (8) of \citet{Suphapolthaworn}, the optical depth for an observer, $o$, denoted as $\tau_o$, is calculated by averaging the areas of the central and planetary caustics over all possible source trajectory angles, representing the fraction of the observer's solid angle covered by the Einstein ring and its perturbed caustics. Under the condition of small optical depth ($\tau_o \ll 1$), the microlensing probability is approximately equal to the optical depth. The total microlensing probability is therefore expressed as

\begin{equation}
\begin{aligned}
    P \approx \sum_{o=0}^{N_o} \tau_o ,
\end{aligned}
\label{eq:total_probability}
\end{equation}
where $N_o$ represents the number of observers.

The average caustic crossing time corresponds to the duration required for the caustic structure produced by the lens system to be traversed by a source star. Following Equation (12) of \citet{Suphapolthaworn}, the caustic crossing time depends on the area of the lensing region, in which both the central and planetary caustics are included. A larger caustic region results in a longer crossing duration, while how quickly the line of sight is swept across by the lensing structure is determined by the relative proper motion between the observer, lens, and source. Hence, the average caustic crossing time for an observer can be written as

\begin{equation}
\label{eqn15}
    \langle t_E \rangle_o = \frac{\sum_{s=0}^{N_s}t_{E,o,s}}{N_s} \ ,
\end{equation}
where $N_s$ is the number of sources.

The frequency of Earth microlensing events is described by the Earth discovery rate. It is dependent on the microlensing probability and the crossing time-scale. When the Earth--Sun lensing region is crossed by the trajectory of a source star, an Earth microlensing event can occur, and the discovery rate can be expressed as:

\begin{equation}
\label{eq18}
\Gamma_o = \frac{2P_o}{\pi\langle t_E\rangle_o} \ .
\end{equation}
Similarly to the total microlensing probability, for a small area of observers, the total Earth discovery rate can be approximated as follows:

\begin{equation}
\label{eq16}
    \Gamma \approx \sum_{o=0}^{N_o}\Gamma_{o} \ . 
\end{equation}
Therefore, the average caustic crossing time for all observers is given by:
\begin{equation}
\label{eq17}
    \langle t_E \rangle = \frac{2P}{\pi\Gamma} \ . 
\end{equation}

\subsection{\textit{Gaia} DR3 Data}
\label{sec2:gaia}
The entire sky was split into equal-area pixels using the HEALPix indexing scheme \citep{gorski_1999}. The microlensing parameters were then estimated for each pixel corresponding to the sky region. Each pixel is given an integer index corresponding to a specific sky region. The sphere is hierarchically divided into $12 \times (2^{\mathrm{level}})^2$ pixels, where the angular resolution of the grid is controlled by the $\rm level$ parameter. The influence of HEALPix resolution was investigated in the previous study by comparing maps generated at levels 6 and 12. Since no significant differences between the resulting microlensing maps were shown by this comparison, a HEALPix level of 6 was adopted throughout this work to provide an appropriate balance between computational efficiency and spatial resolution. This corresponds to 49,152 pixels covering the entire sky, each with an angular resolution of approximately 0.916$^\circ$. 

Each star in the \textit{Gaia} DR3 catalogue is assigned a unique integer identifier, referred to as the \texttt{source\_id}. The HEALPix index at level 12, which corresponds to the highest internal resolution adopted in the \textit{Gaia} data processing pipeline, is contained within this identifier. As a result, the approximate sky position of each star is encoded directly within the identifier. Following the decoding method introduced by \citet{Suphapolthaworn}, the \texttt{source\_id} can be transformed into the corresponding HEALPix pixel number $N$ at a selected lower level using:

\begin{equation}
    N = \frac{\textup{source}\_\textup{id}}{2^{35}\times4^{12-\textup{level}}} \ .
\end{equation}

The \textit{Gaia} DR3 catalogue \citep{Gaia3_2021,Gaia3_2023} contains approximately 1.8 billion stars, representing an increase compared to the 1.69 billion stars included in \textit{Gaia} DR2, which was adopted in previous studies. Although the catalogue extends to approximately \textit{G} = 21.0, its completeness decreases towards fainter magnitudes, and the astrometric parameters required for this study are not provided for all sources. In particular, complete measurements of distance and proper motion are considered important for the microlensing calculations. Consequently, only stars with the necessary astrometric parameters were included in the analysis. As a result, the number of stars is reduced from 1.8 billion stars to approximately 1 billion stars in the case of $G \leq 20.0$. The \textit{G}-band magnitude was adopted as the primary selection criterion in this study, focusing on stars within the range of $G \leq 15.0$ to 20. This magnitude range was selected to investigate the detectability of Earth microlensing events under different source brightness conditions and to examine how the microlensing event rate is influenced by the magnitude limitation.

The most direct effect from the changes between \textit{Gaia} DR2 and DR3 comes from the number of source stars. For \textit{Gaia} DR2, 0.958 billion of the 1.69 billion sources have $G \leq 20.0$ and meet the same astrometric requirements, corresponding to a ratio of 57$\%$, compared with approximately 1.02 billion of 1.81 billion sources (56$\%$) for \textit{Gaia} DR3. The number of stars has increased by about 61 million, or 6$\%$, from the previous study \citep{Suphapolthaworn}. These additional stars are almost all faint, lying at $19.0\leq G\leq20.0$, and the increase is concentrated towards the Galactic bulge. Since the microlensing probability and the Earth discovery rate of each pixel are summed over all observer--source pairs, every additional star directly increases both quantities. \textit{Gaia} DR3 is based on 34 months of observations instead of 22 months \citep{Gaia2_2018,Gaia3_2021}. The completeness of \textit{Gaia} DR3 has improved mainly at the faint end ($G\sim19$--21) and in crowded regions \citep{Gaia3_2021,Fabricius_2021}. Therefore, we expect the largest increase in the microlensing probability and the Earth discovery rate towards the Galactic bulge and the Galactic plane, which dominate the EMZ, and in their antipodal regions.

For each selected star, the following parameters were extracted: \texttt{source\_id}, position, geometric distance ($r_{\text{geo}}$), proper motions in RA and Dec ($\mu_{\alpha}, \mu_{\delta}$), and \textit{G}-band magnitude ($G$), and the microlensing probability, average caustic crossing time, and Earth discovery rate were calculated for each HEALPix index, resulting in $49{,}152$ datasets that corresponded to each pixel at HEALPix level 6.

\subsection{Observer's view magnitude}
An extraterrestrial observer could detect microlensing events produced by Earth. As a result, the apparent brightness of the source, as viewed by the observer, must be expressed in terms of the observed \textit{G}-band magnitude. The observed \textit{G}-band magnitude ($G_{\text{obs}}$) is defined as: 
\begin{equation}
        \label{eq21}
	    G_{\text{obs}} = G_{E}-5\log_{10}\left(\frac{D_s-D_o}{D_s}\right)+A_o \ ,
\end{equation}
where $G_{E}$ is the \textit{G}-band magnitude of the source observed from Earth, $D_s$ is the distance from the Earth to a source, $D_o$ is the distance from the Earth to an observer, and $A_o$ is the total extinction along the line of sight due to interstellar dust. However, the extinction between the Earth and the source does not need to be considered since the apparent magnitude of the source is already expressed in terms of $G_{E}$.

\begin{figure}
    \centering
    \includegraphics[width=0.7\linewidth]{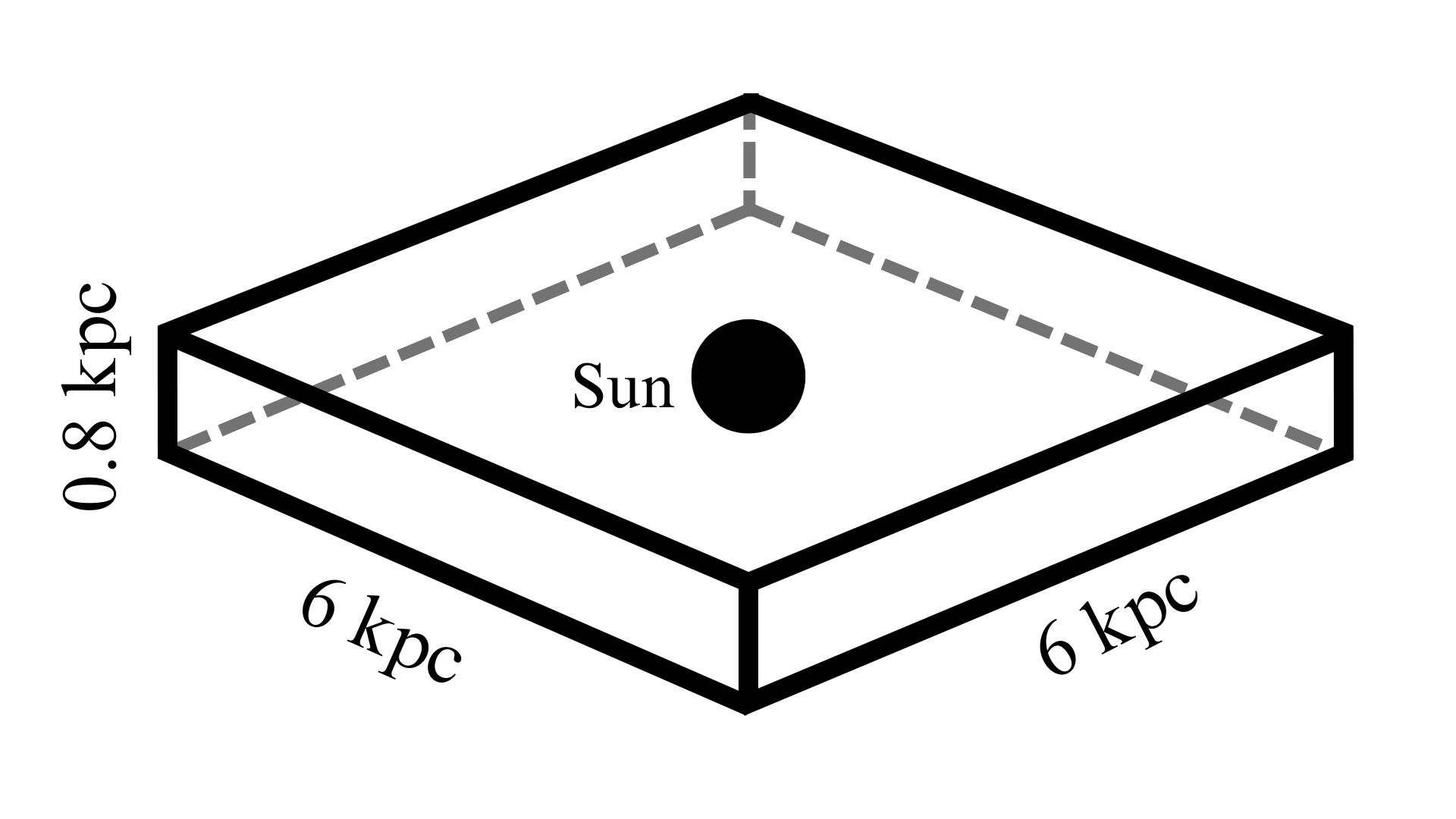}
    \caption{A $6 \times 6 \times 0.8$~kpc$^3$ volume centred on the Sun, located at $(X,Y,Z) = (0,0,0)$. The $X$-axis points toward the Galactic Centre, the $Y$-axis follows the direction of Galactic rotation, and the $Z$-axis points toward the North Galactic Pole.}
    \label{extinction}
\end{figure}

In the geometric configuration, each source star within a given pixel is paired with observers in the corresponding antipodal pixel, which is exactly opposite 180$^\circ$ on the celestial sphere. Each source is compared with every observer located inside its antipodal region. The 3D Galactic dust extinction model \citep{Lallement} is used to determine complete extinction along the line of sight between Earth and each observer, taking into consideration the impact of interstellar dust. Extinction is measured by this model with a resolution of 25 pc, and a Galactic volume of $6 \times 6 \times 0.8$ kpc$^3$, centred on the Sun, is covered, as illustrated in Figure \ref{extinction}.

Each HEALPix pixel is first converted into Galactic coordinates to determine the view direction on the sky. The line of sight in each direction is then sampled at 50 pc intervals and converted to Cartesian coordinates ($x, y, z$). All coordinate data are rounded to the nearest 50 pc grid point to maintain continuity with the extinction model's resolution. Extinction values at each measured position are then retrieved from the FITS extinction cube, preventing repeated counting of the same spatial bin. The total extinction along the line of sight is calculated by summing the extinction values from the Sun to the distance of the observer star. For stars located beyond the coverage of the extinction model, the extinction value from the latest available bin is used for the remaining distance. This approach allows us to estimate the total extinction $A_o$ even when the star lies outside the coverage of the 3D Galactic dust extinction model.

\section{Earth microlensing map}
\label{sec3:EarthDetect_map}
 
Earth microlensing detectability can be investigated by adjusting the limiting magnitude. As a result, 11 Earth detectability maps were generated for various limiting magnitudes, from $G\leq15.0$ to $G\leq20.0$ in steps of 0.5~mag.

\subsection{Microlensing Probability}
The microlensing probability maps demonstrate how different magnitude limits affect the distribution of Earth microlensing events across the sky, as shown in Figure~\ref{fig:emz_map}. Earth microlensing requires the observer, the Sun, and the source star to be aligned. Therefore, each source star in a given pixel is paired with observers in the antipodal pixel. The microlensing probability in each direction depends on the number of observers in that direction and the number of source stars in its antipodal direction. As a result, a region with a high stellar density can produce a high probability in both directions. In the region itself, there are many potential observers, while in its antipode, observers can see the dense region as a large population of background sources. The regions with the highest microlensing probabilities correspond to areas that have higher star density, particularly towards the Galactic bulge and in the directions of the Large and Small Magellanic Clouds (LMC and SMC). The LMC centre is located at approximately $(\mathrm{RA}, \mathrm{Dec}) = (81^\circ, -70^\circ)$, whilst the SMC centre is located at approximately $(\mathrm{RA}, \mathrm{Dec}) = (13^\circ, -73^\circ)$. Since the microlensing probability is proportional to the number of stars, these regions contribute significantly to the microlensing signal and exhibit higher probabilities than the surrounding sky. Consequently, the Galactic bulge, the LMC, the SMC, and their antipodes appear as high-probability regions in the microlensing maps.

For the $G\leq 15.0$ sample, the microlensing probability remains relatively low, although high probabilities can still be observed towards the antipode of the Galactic bulge. At this magnitude limit, the LMC and SMC do not appear as high-probability regions, indicating that detection of Earth through microlensing would be difficult for observers located in these regions. As the limiting magnitude increases from $G\leq 16.0$ to $G\leq 19.0$, the microlensing probability increases, and the structure of the Milky Way becomes more distinct. For the $G\leq 20.0$ sample, the Galactic bulge, the LMC, and the SMC become regions of high microlensing probabilities. The microlensing probability ranges from $9.65 \times 10^{-13}$ to $5.27 \times 10^{-9}$ for the $G \leq 20$ sample.

The changes in the probability maps are mainly caused by stellar magnitude. For the bright star samples ($G\leq 15.0$ to 18.0), the selected observers are mostly nearby bright stars around the Solar System. However, some luminous stars in the Galactic bulge can also be observed at large distances, despite their distance and interstellar extinction. Therefore, these luminous bulge stars can be detected as background sources by observers located towards the anti-bulge, resulting in a higher number of observer--source pairs and a higher microlensing probability towards the anti-bulge.

\begin{figure*}
    \centering
    \includegraphics[width=1\textwidth]{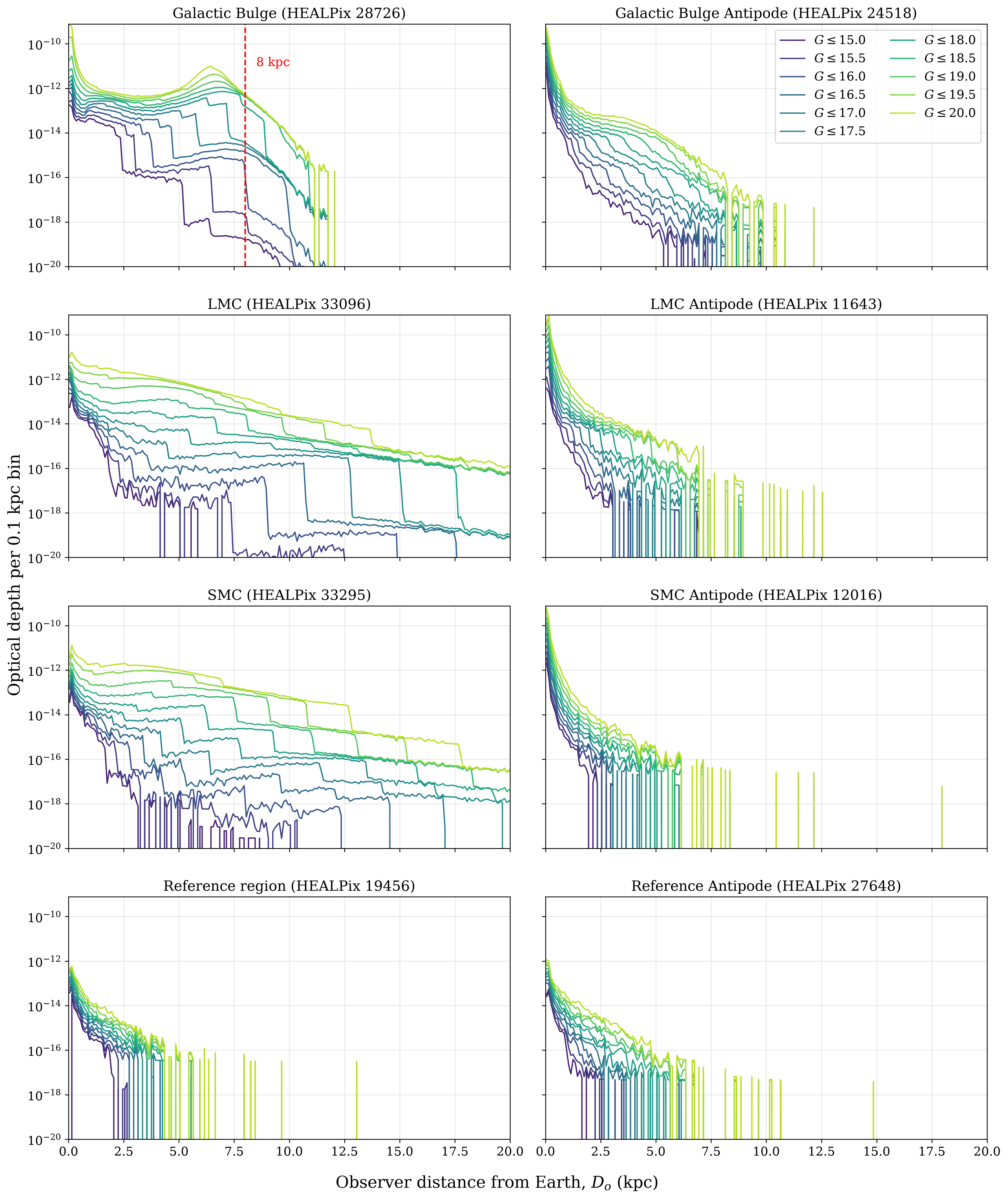}
    \caption{Distribution of the optical depth as a function of observer distance from Earth for different $G$-magnitude limits, shown as histograms with 0.1-kpc bins. The eight panels show four selected regions in the left column and their antipodal directions in the right column: the Galactic Centre, LMC, SMC, and one reference region. The reference region represents a region with low variation in probability. The same colour scheme is used for each magnitude limit across all panels.}
    \label{fig:histogram_opt}
\end{figure*}

This effect can also be observed in the distribution of optical depth with observer distance, as shown in Figure~\ref{fig:histogram_opt}. Three regions with high microlensing probability were selected: the Galactic bulge, the LMC, and the SMC, and each region was compared with its antipode to examine how the optical depth changes with observer distance. A clear double structure is shown in the Galactic bulge panel. At $d\lesssim 1$--$2\text{ kpc}$, high optical depth is shown by all magnitude limits, which decreases rapidly with distance. This is mainly produced by nearby stars around the Solar System. Around $d\sim 2$--$3\text{ kpc}$, the optical depth drops, especially for the bright magnitude limits. This is mainly caused by strong extinction along the Galactic plane. A second peak appears around 6--$7\text{ kpc}$, corresponding to the Galactic bulge. This feature becomes stronger for high magnitude limits, especially $G\leq 19$--$20$, because more bulge stars can be observed. The difference between the bulge and antipode reflects the asymmetric stellar density along these two lines of sight. The optical depth towards the bulge antipode decreases smoothly with distance, with no clear feature around $8\text{ kpc}$. This is expected because the dense bulge population is not contained in the antipodal direction and therefore a corresponding increase in optical depth is not shown.

A long decline in optical depth is shown in the LMC panel. For the bright magnitude limits ($G\le 15$--$16.5$), the optical depth drops at small distances and a step is shown, mainly caused by the extinction grid. For the fainter limits ($G\le 18$--$20$), the decline is much more gradual and remains smooth out to about $44\text{ kpc}$. This is because relatively low extinction is present in the LMC direction, allowing fainter stars to be detected at larger distances. Although the LMC is located at about $50\text{ kpc}$, the observed population is prevented from reaching this distance by the Gaia magnitude limit. A similar shape to the LMC panel is shown in the SMC panel. However, the tail ends earlier, at around $36\text{ kpc}$, even though the SMC is located at about $60\text{ kpc}$. In contrast to the LMC and SMC directions, an extended stellar population that can be observed at large distances is not present in the antipodes. Therefore, the optical depth decreases more rapidly. For the low-variation areas, a reference region was selected that shows little difference in optical depth between the region and its antipode. A similar pattern is shown by both panels, with a smooth decline in optical depth. A similar pattern is also observed in other antipodal regions.

\subsection{Average caustic crossing time}

The caustic crossing time represents the duration of a microlensing event and describes how long a source remains magnified while crossing the lens caustics. This timescale mainly depends on the relative proper motion between the source and the lens. Smaller relative proper motions result in longer crossing times. The average caustic crossing time for different limiting magnitudes is shown in Figure~\ref{fig:emz_map}. These maps illustrate long crossing times along the Galactic plane. This is because both the Sun and most stars in the Galactic disc orbit the Galactic Centre in the same direction. As a result, their projected motions are similar, reducing the relative proper motion and increasing the caustic crossing time. On the other hand, stars in the Galactic halo often show a random and higher-velocity dispersion compared to the disc stars \citep{Schoenrich2012}. Therefore, higher relative motions cause shorter microlensing timescales in halo regions. 

In addition to the LMC and SMC exhibit relatively short caustic crossing times compared to their surrounding regions. This effect occurs because the caustic size depends on the Einstein radius \citep{Einstein_1915}. Observers located in the Magellanic Clouds are situated at large distances from Earth, approximately 50 kpc for the LMC and 62 kpc for the SMC \citep{Macri_2006,Graczyk_2020}. These large observer distances result in smaller Einstein radii and consequently smaller caustic structures. Since the caustic crossing time is proportional to the caustic size, Earth microlensing events observed from the LMC and SMC are expected to have shorter durations. In contrast, the antipodes of the Magellanic Clouds correspond to observers in the Milky Way, where the observer distances are much smaller. The resulting larger Einstein radii produce larger caustic structures and longer caustic crossing times. This geometric effect explains the contrast between the Magellanic Clouds and their antipodes in Figure~\ref{fig:emz_map}. For the $G \leq 20.0$ sample, the average caustic crossing time spans nearly two orders of magnitude, from $7.3 \times 10^{-9}$ to $6.79 \times 10^{-7}$ yr (approximately 0.23 to 21 seconds).

\subsection{Earth discovery rate}
\begin{figure*}
    \centering
    \includegraphics[width=0.95\textwidth]{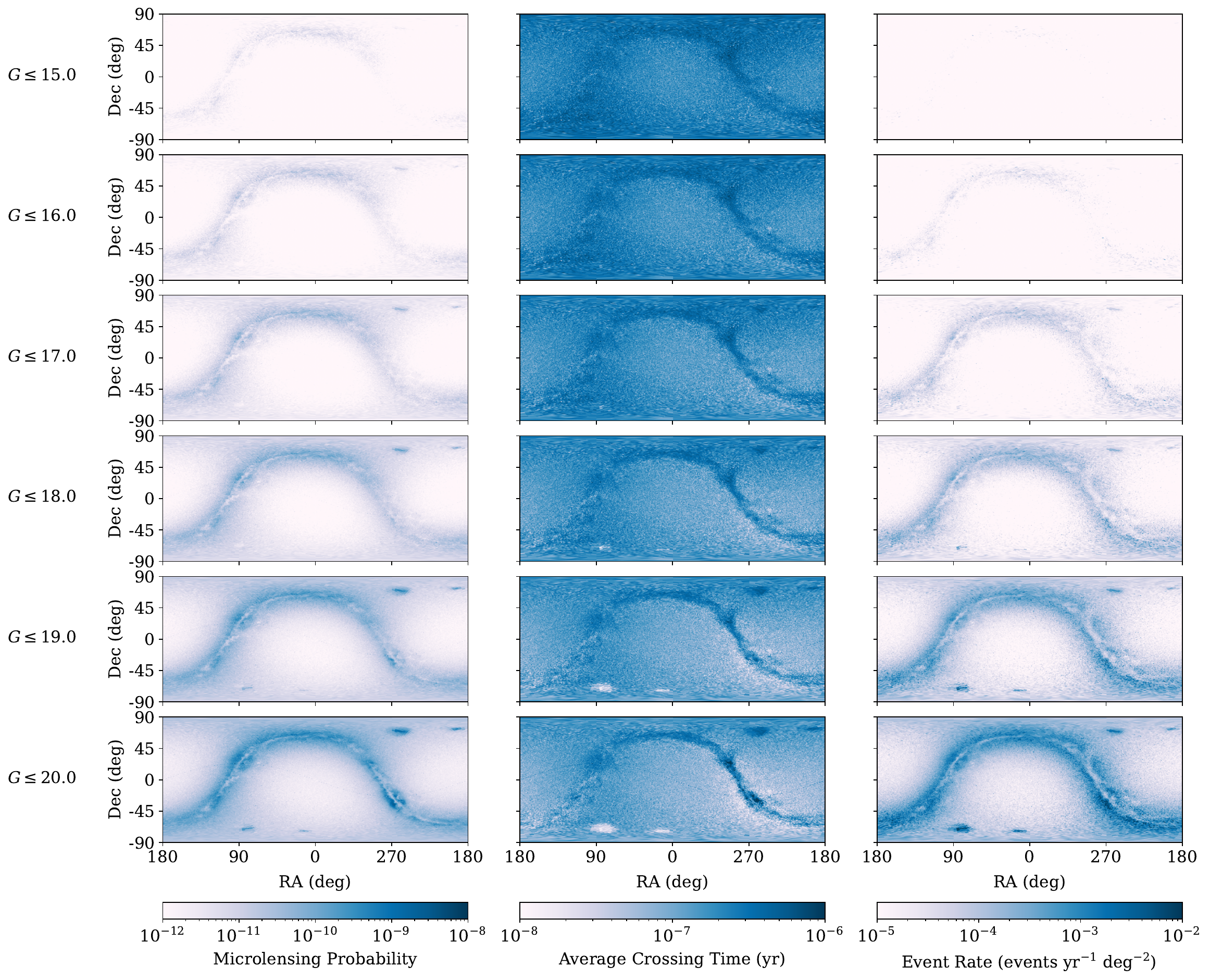}
    \caption{Microlensing probability, average caustic crossing time and Earth discovery rate maps for limiting \textit{G}-band magnitudes of $G \leq 15.0$ to 20.0. The maps exhibit a similar overall pattern across different magnitude limits, while revealing distinct structures as fainter stellar populations are included. The highest event rate regions are concentrated toward dense stellar regions, particularly the Galactic bulge, the Magellanic Clouds, and their antipodal regions.}
    \label{fig:emz_map}
\end{figure*}

Combining the microlensing probability and average caustic crossing time shows that the Earth discovery rate increases as more faint stars are included, as shown in Table~\ref{tab:earth_detectability} and Figure~\ref{fig:emz_map}. At the brighter limit of $G\leq$ 15.0, no significant structures are visible because the microlensing probability is too low. However, as the magnitude limit is extended to include fainter stars, the galactic structures become more distinct. Regions with high Earth discovery rates are concentrated along the Galactic plane.  As the threshold expands to $G \leq 20.0$, the discovery rate increases in the Galactic Centre, the LMC, the SMC, and their antipodes. These increases are due to the larger number of sources included in the fainter magnitude bins. The Earth discovery rate varies between $6.45\times10^{-6}$ and $2.07\times10^{-2}$ events yr$^{-1}$ deg$^{-2}$ across the sky.

\begin{table}
\centering
\setlength{\tabcolsep}{2.5pt}
\renewcommand{\arraystretch}{1.1}
\caption{Earth microlensing detectability parameters for $G \leq 20$. The table lists the HEALPix pixel index, sky coordinates, microlensing probability, average caustic crossing time, and Earth discovery rate for all 49,152 HEALPix pixels.}
\label{tab:earth_detectability}
\begin{tabular}{cccccc}
\toprule
\makecell{\textbf{HP}} &
\makecell{\textbf{RA}\\($^\circ$)} &
\makecell{\textbf{Dec}\\($^\circ$)} &
\makecell{\textbf{$\boldsymbol{P}$}\\
($10^{-12}$)} &
\makecell{\textbf{\textbf{$\langle t_{\rm E}\rangle_o$}}\\($10^{-8}$yr)} &
\makecell{\textbf{$\boldsymbol{\Gamma}$}\\
($10^{-5}$ event yr$^{-1}$ deg$^{-2}$)} \\
\midrule
0 & 45.00000 & 0.59684 & $5.18$ & $4.90$ & $2.14$ \\
1 & 45.70312 & 1.19375 & $2.72$ & $4.71$ & $1.44$ \\
2 & 44.29688 & 1.19375 & $2.58$ & $4.74$ & $1.35$ \\
3 & 45.00000 & 1.79078 & $3.49$ & $4.70$ & $1.48$ \\
$\vdots$ & $\vdots$ & $\vdots$ & $\vdots$ & $\vdots$ & $\vdots$ \\
49151 & 315.00000 & -0.59684 & $7.26$ & $3.08$ & $4.06$ \\
\bottomrule
\end{tabular}
\end{table}

Our calculations, which include extinction corrections and stellar proper motion, show that the Earth discovery rate is highest in regions with high star density and suitable relative proper motions for microlensing. The total Earth discovery rates increase with fainter magnitude limits, as shown in Table~\ref{tab:tot_eventrate}. Compared with previous studies, such as \citet{Suphapolthaworn}, which reported a total discovery rate of roughly 14.7 events per year using \textit{Gaia} DR2 data at $G\leq$ 20.0, our findings show a  lower rate of 11.3 events per year using the \textit{Gaia} DR3 catalogue. This decrease is mainly due to higher extinction values in the updated \textit{Gaia}-2MASS 3D maps of Galactic interstellar dust, which exclude more stars and therefore reduce the number of source–lens pairs. Although \textit{Gaia} DR3 contains about 61 million more stars than \textit{Gaia} DR2 at $G\leq20.0$ (Section~\ref{sec2:gaia}), the updated 3D extinction model removes more observer--source pairs than these additional stars contribute, so the total Earth discovery rate obtained in this work is lower than that of \citet{Suphapolthaworn}.

\begin{figure}
    \centering
    \includegraphics[width=0.5\textwidth]{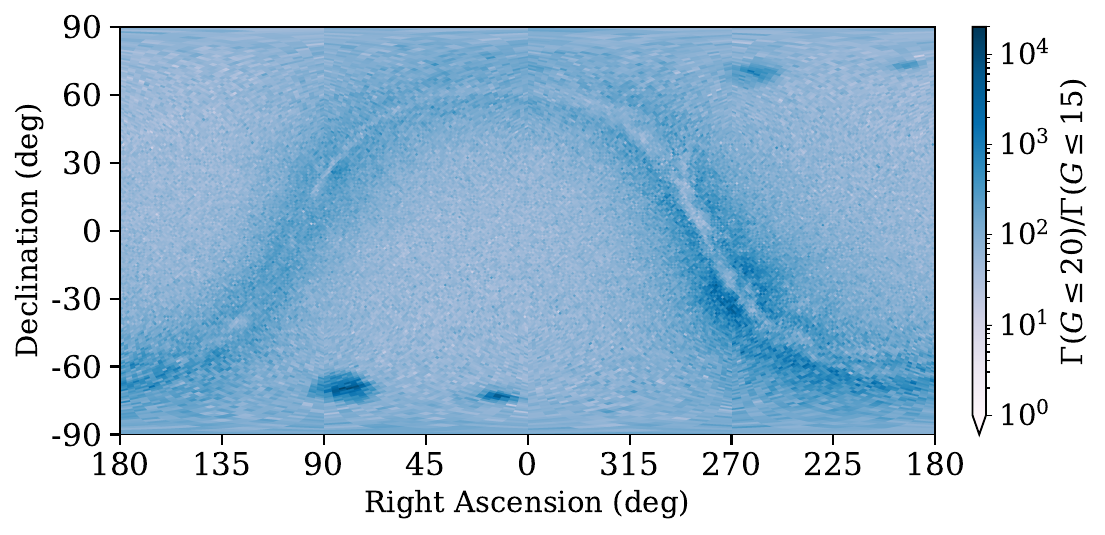}
    \caption{Ratio of the total event rates for the $G \leq 20.0$ and $G \leq 15.0$ samples. The highest ratios are found toward the LMC and SMC, reaching values of approximately $10^{4}$, indicating that the event rate for the $G \leq 20.0$ sample is about $10^{4}$ times higher than that for the $G \leq 15.0$ sample in these regions.}
    \label{fig:er_ratio}
\end{figure}

We also find that the ratio of the event rates between the $G \leq 20.0$ and $G \leq 15.0$ samples is particularly high toward the LMC and SMC, followed by the Galactic bulge, as shown in Figure~\ref{fig:er_ratio}. These regions show the largest differences between the event rate maps. The strongest increase is observed toward the LMC, where the event rate for the $G \leq 20.0$ sample is approximately $10^4$ times greater than that for the $G \leq 15.0$ sample. This increase reflects the large population of faint stars that were included at higher magnitude limits.

\begin{figure*}
    \centering
    \includegraphics[width=0.95\linewidth]{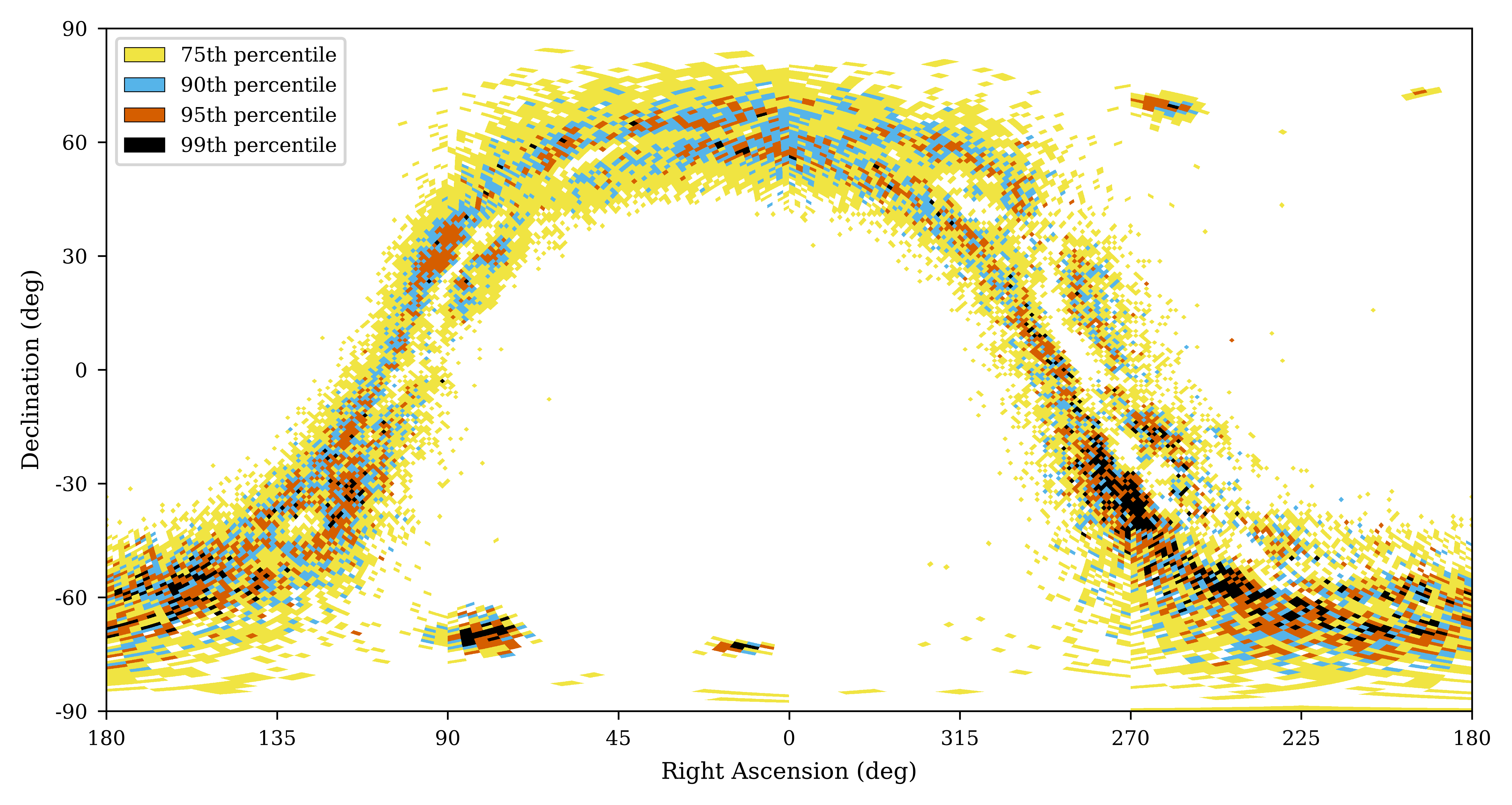}
    \caption{Microlensing event rate map shaded by percentile. The shaded regions represent the spatial distribution of event rates at the 75th (yellow), 90th (light blue), 95th (orange), and 99th (black) percentiles. The top 1\% of pixels, shaded in black, are defined as the Earth Microlensing Zone (EMZ), representing the regions with the highest potential for detecting Earth through gravitational microlensing. This region consists of 495 HEALPix pixels selected from the full-sky map.}
    \label{percentile_zone}
\end{figure*}

In addition, Figure~\ref{percentile_zone} shows that the regions with the highest total microlensing event rates are concentrated toward the Galactic bulge, as indicated by the black shading marking the top 1\% of HEALPix pixels ranked by total event rate. The top 1\% of HEALPix pixels corresponds to 495 pixels. These regions are defined as the EMZ and represent the locations for extraterrestrial observers to detect Earth through gravitational microlensing. The shaded regions corresponding to lower percentiles (75th, 90th, and 95th) exhibit a distribution extending along the Galactic plane.

\section{Magnitude-Dependent Models for the Number of observer stars and Event Rate}
\label{sec4:model}

\begin{figure}
    \centering
    \includegraphics[width=0.5\textwidth]{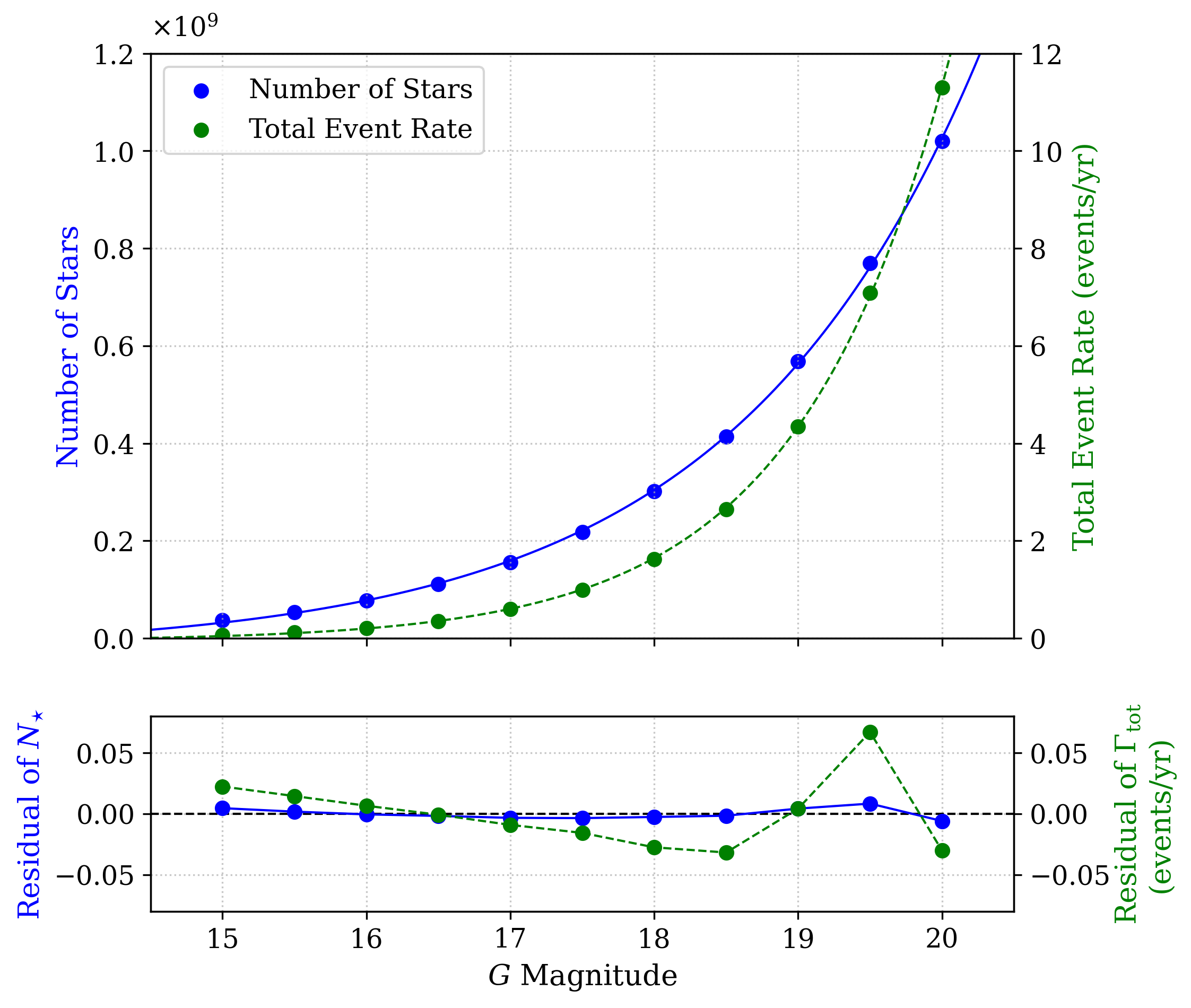}
    \caption{Exponential fitting of the magnitude dependence of stellar counts and total Earth microlensing event rates. The top panels present the relationship between the limiting \textit{G} magnitude and the number of stars (left) and the total Earth microlensing event rate (right). The bottom panels show the residuals between the data and the model predictions.}
    \label{fig:N_plotting}
\end{figure}

The number of observer stars included in the analysis was determined by the adopted \textit{G}-band magnitude limit. Figure~\ref{fig:N_plotting} shows the dependence of the number of observer stars, $N_{\rm \star, model}(G)$, and the total Earth microlensing event rate, $\Gamma_{\rm tot, model}(G)$, on the limiting \textit{G}-band magnitude. Both parameters were fitted as exponential functions of the \textit{G}-band magnitude to describe their increase toward fainter magnitudes. The resulting models are given by:
 
\begin{equation}
    \label{eq23}
    N_{\rm \star,model}(G) = A_Ne^{B_NG}+C_N= [(9.92\times10^{-6})e^{0.579G}-0.0261]\times10^{9}
\end{equation}

\begin{equation}
    \label{eq24}
    \Gamma_{\rm tot,model}(G) = A_{\Gamma}e^{B_{\Gamma}G}+C_{\Gamma} = [(6.24\times10^{-8})e^{0.951G}]-0.0511
\end{equation}

Using the best-fitting parameters, model predictions for the number of stars, $N_{\rm \star, model}$, and the total event rate, $\Gamma_{\rm tot,model}$, were calculated. A comparison between the model predictions and the values obtained from the original dataset is presented in Table~\ref{tab:tot_eventrate}. The model provides a good fit to the original data, with a maximum  residual of approximately 0.07 events/yr for the total event rate. For $G\leq21.0$ and $G\leq22.0$, the predicted total event rates are approximately 29.4 and 76.1 events/yr, respectively. These values are extrapolated from the fitted model beyond the $G\leq20.0$ sample.

\begin{figure}
    \centering
    \includegraphics[width=0.5\textwidth]{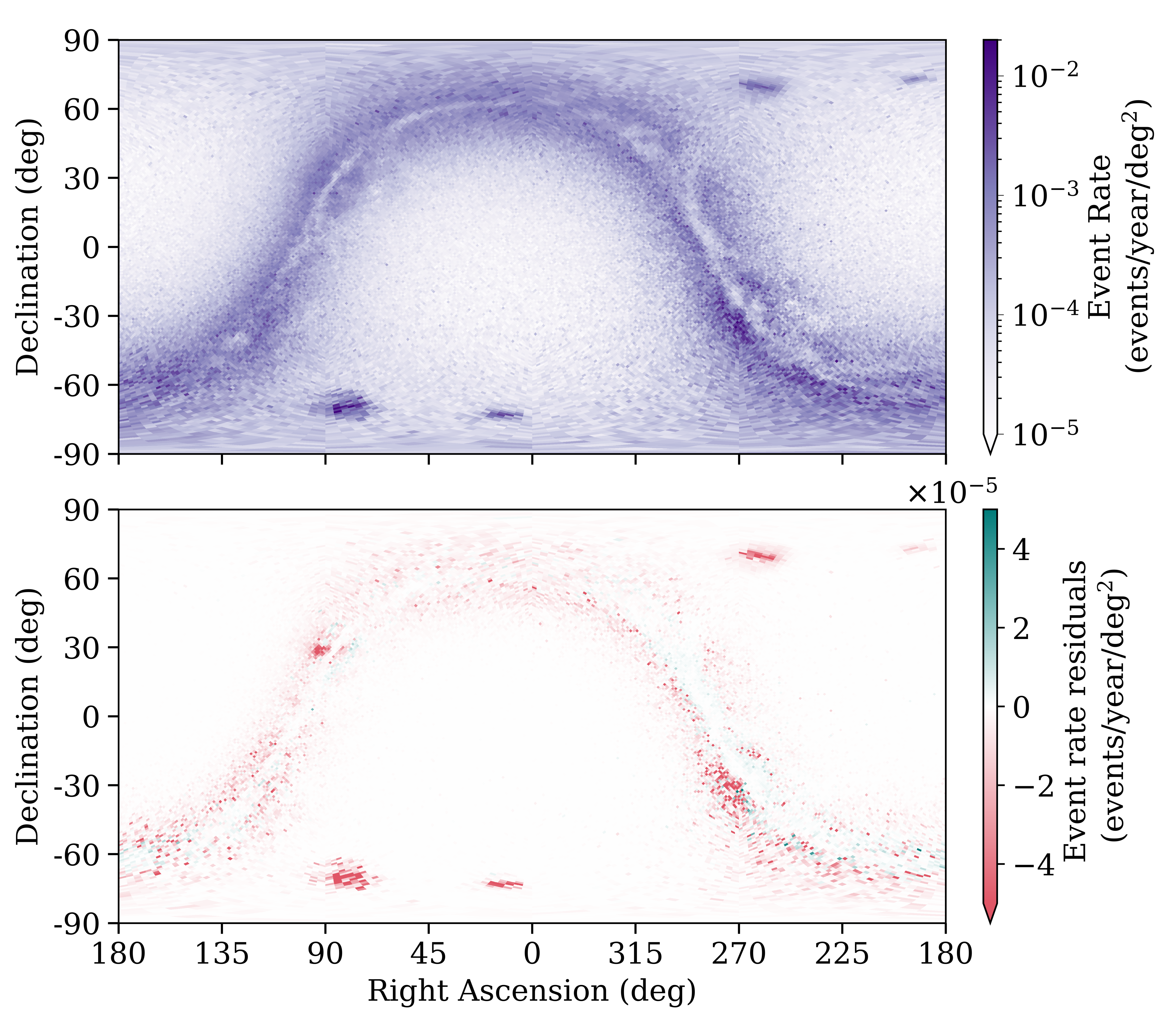}
    \caption{Event rate map (top) and residual map (bottom) for the $G \leq 20.0$ sample generated from the model data. The event rate map shows the same distribution pattern as the map generated from the real data. The residual map shows the difference between the event rates from the real data and the predicted model rates, with values on the order of $10^{-5}$ events~yr$^{-1}$~deg$^{-2}$. Pink regions indicate lower event rates in the real data than in the model, while green regions indicate higher event rates. The largest residuals are concentrated along the Galactic plane, the Magellanic Clouds, and their antipodes. Most of these largest residuals are negative, as the exponential model overestimates the event rate at $G\leq20.0$ in crowded regions where the completeness of \textit{Gaia} decreases at faint magnitudes.}
    \label{fig:er_model}
\end{figure}

In addition, equation~(\ref{eq24}) was fitted to the event rates of each HEALPix pixel, and the best-fitting parameters are listed in Table~\ref{tab:fitparam}. The Earth discovery rate map was generated using the best-fitting model and is shown in Figure~\ref{fig:er_model}. The model reproduces the overall distribution of the original event rate map. To evaluate the model performance, the residual map, defined as $(\Gamma_{\rm real}-\Gamma_{\rm model})$, was computed and is presented in Figure~\ref{fig:er_model}. The residuals are quite small, with differences on the order of $10^{-5}$ events yr$^{-1}$ deg$^{-2}$. The high residuals are concentrated toward the Galactic plane and the Magellanic Clouds, where the event rates are highest. The residuals are predominantly negative, indicating that the model slightly overestimates the event rate. These large negative residuals are mainly found in crowded, high-extinction regions where the completeness of \textit{Gaia} DR3 decreases at the faint end. As a result, the event rate increases more slowly than predicted at $G\leq20.0$, leading to an overestimation by the model at the faintest magnitude limit. Nevertheless, the overall consistency between the model and the original data is acceptable, demonstrating that the exponential model could be used to predict event rates for different limiting \textit{G}-band magnitudes.

\begin{table}
	\centering
	\caption{Comparison between the calculated total Earth discovery rate and the model predictions as a function of \textit{G}-band magnitude limit. $\Gamma_{\rm tot}$ denotes the total microlensing event rate, and $N_{\rm \star}$ is the number of stars included at each magnitude limit.}
	\label{tab:tot_eventrate}
	\begin{tabular}{ccccc}
		\hline
		\textbf{$G$} &
		\makecell{$\boldsymbol{\Gamma_{\rm tot}}$ \\ (events/yr)} &
		\makecell{$\boldsymbol{\Gamma_{\rm tot,model}}$ \\ (events/yr)} &
		\makecell{$\boldsymbol{N_{\rm \star}}$\\($\times10^9$)} &
		\makecell{$\boldsymbol{N_{\rm \star,model}}$($\times10^9$)}\\
		\hline
		15.0   & 0.0692 & 0.0467 & 0.0368 & 0.0326 \\
		15.5 & 0.121  & 0.106  & 0.0535 & 0.0523 \\
		16.0   & 0.209  & 0.202  & 0.0774 & 0.0786 \\
		16.5 & 0.356  & 0.356  & 0.111  & 0.114 \\
		17.0   & 0.596  & 0.604  & 0.156  & 0.161 \\
		17.5 & 0.989  & 1.00   & 0.218  & 0.223 \\
		18.0   & 1.62   & 1.64   & 0.302  & 0.307 \\
		18.5 & 2.65   & 2.68   & 0.414  & 0.419 \\
		19.0   & 4.35   & 4.34   & 0.568  & 0.568 \\
		19.5 & 7.09   & 7.01   & 0.770  & 0.768 \\
		20.0   & 11.3   & 11.3   & 1.02   & 1.03 \\
		\hline
	\end{tabular}
\end{table}

\begin{table}
\centering
\caption{Best-fitting parameters for each HEALPix pixel obtained from the exponential model given by Equation~\ref{eq24}. The parameter $A_{\Gamma}$ sets the overall scale of the event rate, $B_{\Gamma}$ determines the rate of exponential growth with limiting magnitude, and $C_{\Gamma}$ represents a constant offset.
}
\label{tab:fitparam}
\begin{tabular}{cccc}
\hline
\textbf{HP} & 
\makecell{\textbf{$A_{\Gamma}$} \\ ($\times10^{-11}$)} & 
\textbf{$B_{\Gamma}$} & 
\makecell{\textbf{$C_{\Gamma}$} \\ ($\times10^{-7}$)} \\
\hline
0     & 6.23  & 0.638 & -3.83 \\
1     & 8.27  & 0.605 & -4.83 \\
2     & 0.715 & 0.723 & -1.03 \\
3     & 1.94  & 0.678 & -1.97 \\
4     & 37.8  & 0.564 & -10.7 \\
5     & 9.70  & 0.637 & -7.95 \\
\multicolumn{4}{c}{\vdots} \\
24575 & 0.415 & 0.931 & -58.7 \\
24576 & 19.7  & 0.734 & -165 \\
24577 & 4.93  & 0.723 & -8.77 \\
24578 & 0.479 & 0.832 & -7.13 \\
24579 & 7.36  & 0.757 & -76.9 \\
\multicolumn{4}{c}{\vdots} \\
49147 & 4.05  & 0.771 & -35.0 \\
49148 & 0.0467 & 0.959 & -5.36 \\
49149 & 1.04  & 0.787 & -14.0 \\
49150 & 0.379 & 0.874 & -14.9 \\
49151 & 0.632 & 0.784 & -4.40 \\
\hline
\end{tabular}
\end{table}

\begin{table*}
\centering
\caption{Top 10 stars ranked by Earth discovery rates. $P$ represents the microlensing probability, $\Gamma$ is the Earth discovery rate , and HP index refers to the HEALPix pixel in which the source resides.}
\begin{tabular}{crrrccc}
\toprule
\textbf{Rank} & 
\textbf{source\_id} & 
\makecell{\textbf{RA} \\ ($^\circ$)} & 
\makecell{\textbf{Dec} \\ ($^\circ$)} &
\makecell{\textbf{$P$} \\ ($\times 10^{-10}$)} & 
\makecell{$\boldsymbol{\Gamma}$ \\ ($\times 10^{-3}$ event yr$^{-1}$deg$^-2$)} &
\textbf{HP} \\
\midrule
1 & 470826482637310080 & 67.80919 &
58.96798  & 2.52 & 1.64 & 3345 \\

2 & 470826482637310848 & 67.81389 & 
58.96948  & 2.52 & 1.60 & 3345 \\

3 & 2009481748875806976  & 348.33773 &
57.16967 & 2.52 &1.36 & 14278 \\

4 & 527956488340229632  & 8.14303 &
67.23433 & 2.41 & 1.36 & 3751 \\

5 & 5853498713190525696 & 217.39232 &
-62.67607 & 2.82 & 1.32 & 41591 \\

6 & 1872046609345556480 & 267.01612 & 
70.88157 & 1.30 & 1.31 & 13301 \\

7 & 527956488339113600 & 8.14284 &
67.23328  & 2.40 & 1.30 & 3751 \\

8 & 1872046574983497216 & 316.74848 &
38.76386 & 1.30 & 1.29 & 13301 \\

9 & 1638979384378696704 & 267.01612 &
70.88157  & 3.17 & 1.27 & 11645 \\

10 & 523433578540463488  & 16.79981 &
63.94274 & 1.76 & 1.11 & 3719 \\
\bottomrule
\end{tabular}
\label{top10_eventrate}
\end{table*}

\begin{figure*}
	\includegraphics[width=\linewidth]{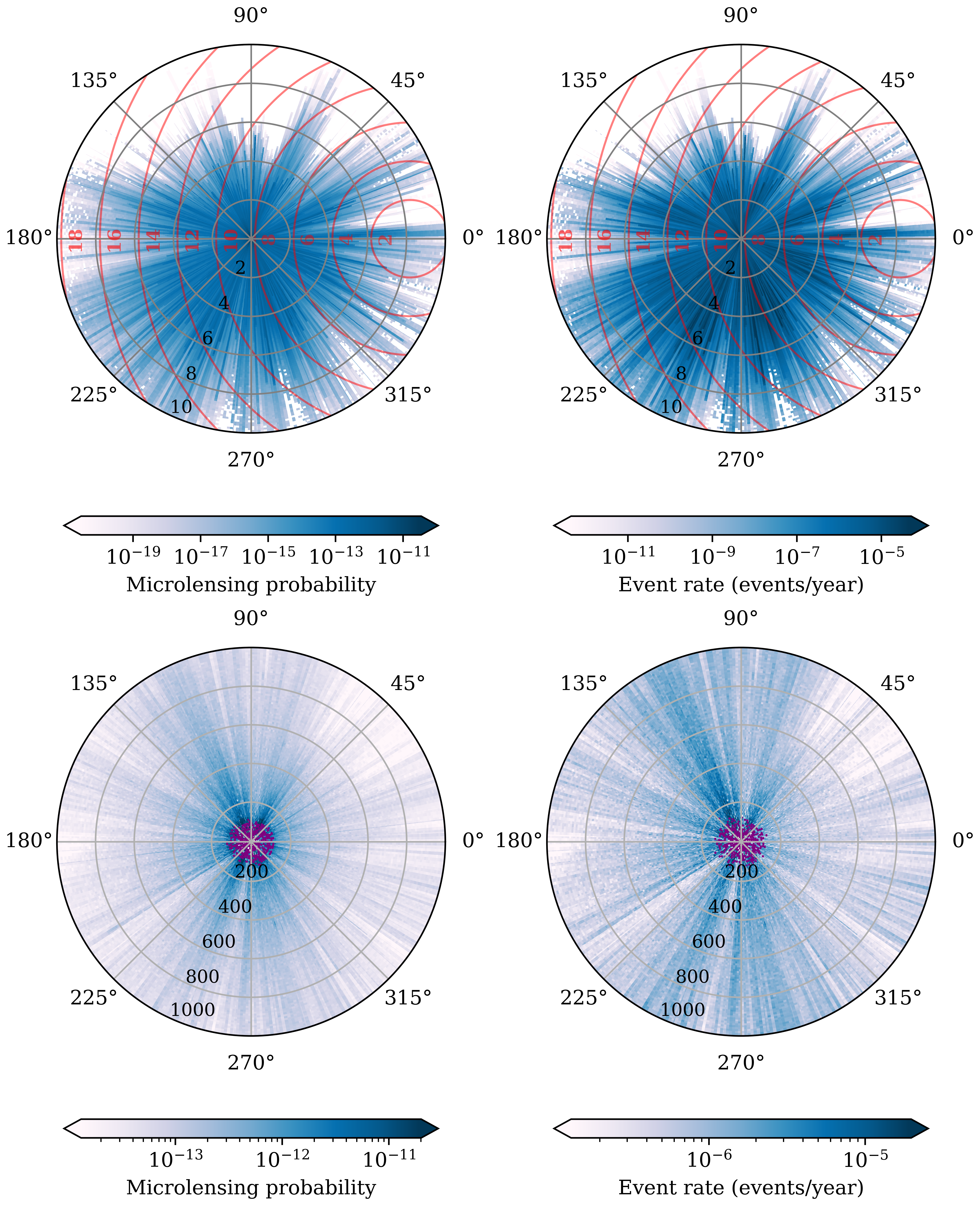}
    \caption{Distance-dependent distributions of the microlensing probability and Earth discovery rate along the Galactic plane. The top panels show the values summed at 100 pc intervals up to a distance of 10 kpc from the Solar position, which is located at the centre of the plot. The red circles indicate Galactocentric distance intervals in units of kpc. The bottom panels show the same distributions calculated at a distance interval of 10 pc up to 1 kpc. The purple dot marks the location of the highest microlensing probability and Earth discovery rate.}
    \label{fig:sumdist}
\end{figure*}

In addition, we investigate the distance dependence of the microlensing probability and Earth discovery rate in Galactic coordinates, as shown in Figure~\ref{fig:sumdist}. By summing contributions every 100 pc up to a distance of 10 kpc along the Galactic plane ($b=0^\circ$), both the microlensing probability and event rate exhibit their highest values near the Solar position and gradually decrease with increasing distance. We also performed an analysis by summing the contributions at 10 pc intervals up to a distance of 1 kpc to identify nearby stars with the highest Earth discovery rates. The resulting maps show that the highest values are concentrated within approximately 200 pc of the Solar position. The concentration of high discovery rates within approximately 200 pc indicates that nearby stars make a substantial contribution to the Earth microlensing discovery rate. Importantly, the stars within 200 pc are located in the Galactic environment of the Solar neighbourhood and therefore lie within the Galactic Habitable Zone (GHZ). The Galactic Habitable Zone is located around a Galactocentric distance of 7–9 kpc and widens with time \citep{Lineweaver2004}. It is important to consider this condition when studying the possibility of the existence of life-as-we-know-it. The exoplanetary systems listed in Table~\ref{tab:exoplanet_systems} are located in this zone. However, the GHZ represents only a large-scale Galactic condition. The habitability of individual planets also depends on the habitable zone around their host stars, which is determined by the properties of the individual stars.

\begin{figure*}
	\includegraphics[width=\linewidth]{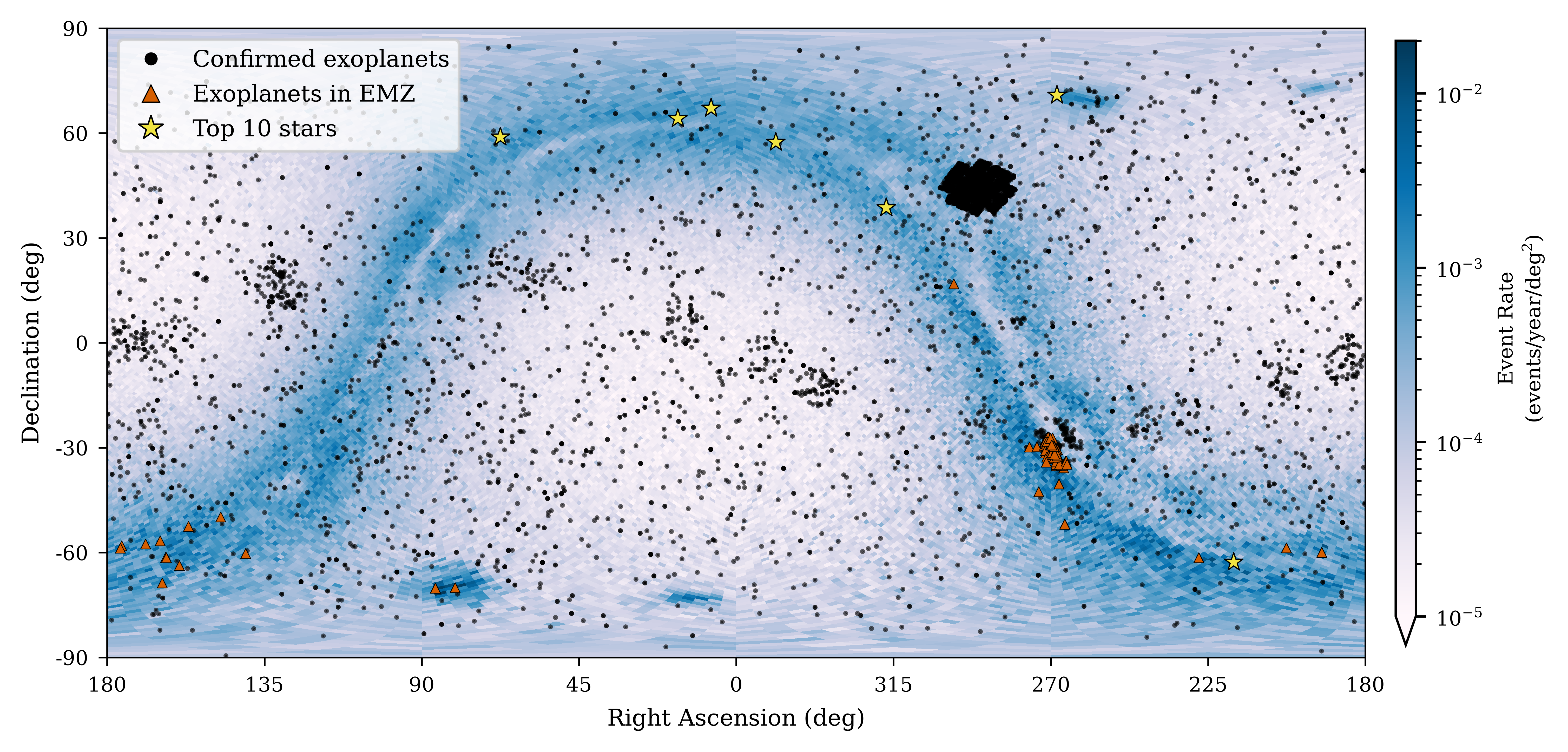}
    \caption{Earth discovery rate map for the $G \leq 20.0$ sample. Black dots mark the positions of 6,298 exoplanets confirmed as of 29 June 2026. Orange triangles indicate confirmed exoplanets located within the EMZ, and yellow stars show the ten stars with the highest event rate.}
    \label{fig:top10stars}
\end{figure*}

\section{Exoplanetary Systems as Potential Targets} 
\label{sec5:exoplanet}

The ten stars with the highest event rates were identified and are listed in Table~\ref{top10_eventrate}. Their locations on the sky are shown in Figure~\ref{fig:top10stars}. Most of these stars are located near the antipode of the Galactic bulge and are also in the same HEALPix regions identified in previous studies. However, the event rates obtained in this work are slightly higher than those reported in previous studies. These results suggest that this region might be a promising target for future observations.
Nevertheless, these highest event rate stars are not located within the EMZ region (defined as the top 1\% of HEALPix pixels ranked by event rate), and not all of these stars have confirmed planetary systems. Therefore, we selected the ten known exoplanet-hosting systems with the highest predicted event rates, as listed in Table~\ref{tab:exoplanet_systems}.

Among these systems is the terrestrial exoplanet Proxima Centauri b, which orbits the nearby M-type star Proxima Centauri within its habitable zone. Proxima Centauri b has a minimum mass of approximately 1.06 $M_{\oplus}$, an orbital period of 11.2 days, and a semi-major axis of 0.0486 AU. The planet was discovered in 2016 \citep{Anglada_Escud__2016}. Its location in a high event rate region is particularly interesting, as it suggests that such regions could be promising targets for future studies of Earth-like planets and Earth microlensing detectability.

A total of 123 confirmed exoplanets are located within the EMZ. The ten exoplanet systems with the highest event rates in EMZ are listed in Table~\ref{tab:top10_emz}. These exoplanet systems are mainly located toward the Galactic bulge, where the high stellar density increases the chance of microlensing alignments.
In the HEALPix pixel with the highest event rate (HEALPix 28726), three known exoplanet systems are located toward the Galactic bulge: OGLE-2015-BLG-1649L b \citep{ogle1649_2019}, KMT-2023-BLG-0466L b \citep{kmt0466_2026}, and KMT-2024-BLG-1281L b \citep{kmt1281_2025}, whose properties are listed in Table~\ref{tab:top10_emz}.
Upcoming observatories such as the Nancy Grace Roman Space Telescope \citep{Nancy_2015} and Euclid \citep{Penny_2013,McDonald_2014} will increase the number of known exoplanetary systems within the EMZ.

Most exoplanets within the EMZ are located at large distances from Earth, making them challenging observational targets. Therefore, nearby stars should be given higher priority for future observational campaigns. The nearest exoplanet located within the EMZ is GJ 341 b, at a distance of approximately 10 pc from Earth. GJ 341 b is a terrestrial exoplanet orbiting an M-type star. It has a mass of approximately 4~$M_{\oplus}$, an orbital period of 7.6 days, and a semi-major axis of 0.0591 AU. The planet was discovered in 2025 \citep{GJ341b_2025}. Nevertheless, GJ 341 b orbits very close to its host star and lies outside the habitable zone. Although most of the known exoplanets within the EMZ are located at large distances, nearby exoplanets within the EMZ may remain undiscovered. Therefore, searching for new exoplanets within the EMZ may be an important strategy for future SETI studies, as nearby exoplanets may provide potential targets for investigating the presence of extraterrestrial life.

\begin{table*}
\centering
\footnotesize
\caption{The top 10 confirmed exoplanet systems with the highest Earth discovery rates.}
\label{tab:exoplanet_systems}
\setlength{\tabcolsep}{2.5pt}
\renewcommand{\arraystretch}{1.1}
\begin{tabular}{clccccccl}
\toprule
\textbf{Rank} &
\textbf{Exoplanet} &
\makecell{\textbf{RA}\\($^\circ$)} &
\makecell{\textbf{Dec}\\($^\circ$)} &
\makecell{\boldmath$\Gamma$\\($\times10^{-3}$ event yr$^{-1}$ deg$^{-2}$)} &
\makecell{\textbf{$M_p$/$M_p\sin(i)$}\\($M_\oplus$)} &
\makecell{\textbf{$M_\star$}\\($M_\odot$)} &
\makecell{\textbf{Distance}\\(pc)} &
\textbf{Reference}\\
\midrule

\multirow[t]{6}{*}{1}
& HD 219134 b & \multirow[t]{6}{*}{348.33773} & \multirow[t]{6}{*}{57.16967} & \multirow[t]{6}{*}{1.36} & 4.74 & 0.81 & 6.53 & \citet{HD219134b_2015}\\
& HD 219134 c & & & & 4.36 & 0.81 & 6.53 & \citet{HD219134b_2015}\\
& HD 219134 d & & & & 16.2 & 0.81 & 6.53 & \citet{HD219134b_2015}\\
& HD 219134 f & & & & 7.30 & 0.81 & 6.53 & \citet{HD219134fg_2015}\\
& HD 219134 g & & & & 11.0 & 0.81 & 6.53 & \citet{HD219134b_2015}\\
& HD 219134 h & & & & 108 & 0.81 & 6.53 & \citet{HD219134fg_2015}\\

\multirow[t]{2}{*}{2}
& Proxima Centauri b &  \multirow[t]{2}{*}{217.39232} &  \multirow[t]{2}{*}{-62.67607} & \multirow[t]{2}{*}{1.32} & 1.06 & 0.1221 & 1.30 & \citet{Anglada_Escud__2016}\\
& Proxima Centauri d & & & & 0.26 & 0.1221 & 1.30 & \citet{Su_rez_Mascare_o_2025}\\

\multirow[t]{2}{*}{3}
& GJ 687 b &  \multirow[t]{2}{*}{264.10405} &  \multirow[t]{2}{*}{68.33350} & \multirow[t]{2}{*}{0.875} & 17.2 & 0.413 & 4.55 & \citet{GJ687b_2014}\\
& GJ 687 c & & & & 16.0 & 0.413 & 4.55 & \citet{GJ687c_2020}\\

\multirow[t]{4}{*}{4}
& Barnard's Star b & \multirow[t]{4}{*}{269.44850} & \multirow[t]{4}{*}{4.73942} & \multirow[t]{4}{*}{0.685} & 0.37 & 0.162 & 1.83 & \citet{Bernard_b_2024}\\
& Barnard's Star c &  &  & & 0.335 & 0.162 & 1.83 & \citet{Bernard_2025}\\
& Barnard's Star d &  &  & & 0.263 & 0.162 & 1.83 & \citet{Bernard_2025}\\
& Barnard's Star e &  &  & & 0.193 & 0.162 & 1.83 & \citet{Bernard_2025}\\

\multirow[t]{2}{*}{5}
& HD 260655 b & \multirow[t]{2}{*}{99.29143} & \multirow[t]{2}{*}{17.56632} & \multirow[t]{2}{*}{0.485} & 2.14 & 0.439 & 10.0 & \citet{HD260655_2022}\\
& HD 260655 c &  &  & & 3.09 & 0.439 & 10.0 & \citet{HD260655_2022}\\

6
& GJ 422 b & 168.98041 & -57.54240 & 0.306 & 11.1 & 0.350 & 12.7 & \citet{GJ422_2014}\\

7
& Gl 49 b & 15.66895 & 62.34545 & 0.280 & 5.63 & 0.515 & 9.85 & \citet{Gl49_2019}\\

\multirow[t]{2}{*}{8}
& GJ 15 A b & \multirow[t]{2}{*}{4.61323} & \multirow[t]{2}{*}{44.02479} & \multirow[t]{2}{*}{0.239} & 3.03 & 0.380 & 3.56 & \citet{GJ15A_b_2014}\\
& GJ 15 A c &  &  & & 36.0 & 0.380 & 3.56 & \citet{GJ15A_c_2018}\\

9
& Kapteyn c & 77.95994 & -45.04381 & 0.224 & 7.0 & 0.281 & 3.93 & \citet{kapteyn_2014}\\

10
& HD 180617 b & 289.22765 & 5.16298 & 0.193 & 12.2 & 0.450 & 5.91 & \citet{HD180617_2018}\\

\bottomrule
\end{tabular}
\end{table*}

\begin{table*}
\centering
\caption{The top 10 confirmed exoplanet systems located in EMZ.}
\label{tab:top10_emz}
\setlength{\tabcolsep}{2.5pt}
\renewcommand{\arraystretch}{1.1}
\begin{tabular}{clccccccl}
\toprule
\textbf{HP} &
\textbf{Exoplanet} &
\makecell{\textbf{RA}\\($^\circ$)} &
\makecell{\textbf{Dec}\\($^\circ$)} &
\makecell{\textbf{$\boldsymbol{\Gamma}$}\\
($10^{-3}$ event yr$^{-1}$ deg$^{-2}$)} &
\makecell{\textbf{$M_p$/$M_p\sin(i)$}\\($M_\mathrm{J}$)} &
\makecell{\textbf{$M_\star$}\\($M_\odot$)} &
\makecell{\textbf{Distance}\\(pc)} &
\textbf{Reference}\\
\midrule

\multirow[t]{3}{*}{28726}
& OGLE-2015-BLG-1649L b & 271.20504 & -32.63303 & \multirow[t]{3}{*}{16.9} & 2.54 & 0.34 & 4230 & \citet{ogle1649_2019}\\
& KMT-2023-BLG-0466L b & 270.61000 & -33.00297 & & 3.25 & 0.44 & 6800 & \citet{kmt0466_2026}\\
& KMT-2024-BLG-1281L b & 270.16937 & -32.71425 & & 0.06 & 0.32 & 7180 & \citet{kmt1281_2025}\\

\multirow[t]{3}{*}{33091}
& HD 39194 b & \multirow[t]{3}{*}{86.12907} & \multirow[t]{3}{*}{-70.13824} & \multirow[t]{3}{*}{16.1} & 0.0145 & 0.86 & 26.4 & \citet{hd39194_2021}\\
& HD 39194 c &  &  & & 0.0236 & 0.86 & 26.4 & \citet{hd39194_2021}\\
& HD 39194 d &  &  & & 0.0162 & 0.86 & 26.4 & \citet{hd39194_2021}\\

\multirow[t]{3}{*}{28729}
& KMT-2017-BLG-1146L b & 269.10583 & -33.14247 & \multirow[t]{3}{*}{11.6} & 0.71 & 0.33 & 6500 & \citet{KMT1146_2019}\\
& OGLE-2016-BLG-1093L b & 269.00429 & -32.71347 & & 0.71 & 0.46 & 8120 & \citet{OGLE1093_2022}\\
& KMT-2016-BLG-1337L b & 269.13004 & -33.03419 & & 0.28 & 0.54 & 6920 & \citet{KMT1337_2026}\\

\multirow[t]{1}{*}{28775}
& KMT-2021-BLG-0119L b & 274.00050 & -29.74390 & 9.39 & 5.97 & 0.69 & 3130 & \citet{KMT0119_2022} \\

\multirow[t]{2}{*}{37247}
& OGLE-TR-111 b & 163.32410 & -61.40570 & \multirow[t]{2}{*}{7.94} & 0.53 & 0.82 & 1068 & \citet{OGLE111_2004} \\
& OGLE-TR-113 b & 163.10100 & -61.44690 & & 1.08 & 0.79 & 570 & \citet{OGLE113_2004}\\

\bottomrule
\end{tabular}
\end{table*}

\section{Conclusions}
\label{sec6:conclusion}

From an alternative perspective, we consider the possibility that extraterrestrial civilizations could use the microlensing technique to detect Earth. We construct the Earth Microlensing Zone (EMZ) map, which identifies regions of the sky from which Earth could be detected through gravitational microlensing. Our methodology follows the framework developed by \citet{Suphapolthaworn}, while updating the analysis using the latest \textit{Gaia} DR3 catalogue and an improved three-dimensional Galactic extinction model. We select \textit{Gaia} sources with limiting magnitudes ranging from $G \leq 15.0$ to $G \leq 20.0$ in intervals of 0.5 magnitudes to investigate how the inclusion of fainter stars affects the Earth discovery rate.

Our results demonstrate that the microlensing probability and Earth discovery rate are mostly influenced by the number of stars, with the Galactic bulge, the LMC, and the SMC identified as the areas of high event rates. For the $G \leq 20.0$, the Earth microlensing event rate varies across the sky, ranging from $6.45 \times 10^{-6}$ to $2.07 \times 10^{-2}$ events yr$^{-1}$ deg$^{-2}$. 
For bright stars with $G \leq 15$, the total Earth discovery rate is only 0.0692 events per year from about 36.8 million stars. Extending the sample to stars with $G \leq 20.0$ provides a more complete estimate, resulting in a total Earth discovery rate of 11.3 events per year from approximately 1.02 billion stars. The results show that both the number of stars and the total Earth microlensing event rate increase exponentially with increasing limiting \textit{G}-band magnitude. The EMZ is mainly concentrated toward the Galactic bulge, as indicated by the top 1\% of regions ranked by Earth microlensing event rate. Nevertheless, comparison with previous studies shows that the updated 3D extinction model used in this study gives lower event rates, particularly along the Galactic plane, where extinction is strongest. The extinction correction reduces the number of detectable source stars, resulting in a lower total Earth discovery rate.

The ten stars with the highest microlensing event rates are mostly concentrated near the antipode of the Galactic bulge. These targets are consistent with previous studies, as they are located in the same HEALPix pixels and show similar rankings. However, the updated calculations using the \textit{Gaia} DR3 catalogue result in slightly higher event rates. The similar results indicate that the locations of the predicted high event rate areas remain similar, suggesting that these regions could be useful for future Earth microlensing studies. Among the exoplanet-hosting systems with high event rates, Proxima Centauri b is a nearby terrestrial exoplanet located within the habitable zone of its host star. In addition, we investigated known exoplanets within the EMZ and found that most are distant from Earth and located toward the Galactic bulge. These exoplanets could be considered potential targets for future SETI missions.
Consequently, future observational campaigns and space missions could focus on regions with higher predicted Earth microlensing event rates.

\section*{Acknowledgements}
This work has used data from the European Space Agency (ESA) Gaia mission {\it Gaia} (\url{https://www.cosmos.esa.int/gaia}), processed by the {\it Gaia} Data Processing and Analysis Consortium (DPAC, \url{https://www.cosmos.esa.int/web/gaia/dpac/consortium}). Funding for the DPAC has been provided by national institutions, in particular the institutions participating in the {\it Gaia} Multilateral Agreement.\\[1em]
This work is supported by the Fundamental Fund of Thailand Science Research and Innovation (TSRI) through the National Astronomical Research Institute of Thailand (Public Organization) (FFB700062/0269).

\section*{Data Availability}
The complete tables of Earth microlensing detectability parameters for $G \leq 20$, including all 49,152 HEALPix pixels and the best-fitting parameters for each pixel obtained from the exponential model, are available in the online supplementary material.


\bibliographystyle{mnras}
\bibliography{cite} 




\bsp	
\label{lastpage}
\end{document}